\documentclass[11pt,a4paper]{article}
\usepackage{amsmath,amssymb,amsthm}
\usepackage{booktabs}

\usepackage[hidelinks]{hyperref}
\hypersetup{
  pdftitle={The Post correspondence problem with four pairs},
  pdfsubject={Undecidability of ordinary binary Post correspondence with four pairs},
  pdfauthor={Vesa Halava, Ville Salo}
}

\allowdisplaybreaks[1]
\newtheorem{theorem}{Theorem}
\newtheorem{proposition}[theorem]{Proposition}
\newtheorem{lemma}[theorem]{Lemma}

\theoremstyle{definition}
\newtheorem{runningexample}{Running example}
\theoremstyle{plain}

\title{The Post Correspondence Problem with Four Pairs}
\author{Vesa Halava \qquad  Ville Salo\thanks{Supported by the Research Council of Finland under Academy Project grant no.~346566.} \\
Department of Mathematics and Statistics\\ University of Turku, Finland\\
email:\href{mailto:vesa.halava@utu.fi}{\texttt{vesa.halava@utu.fi}}
\qquad
\href{mailto:ville.salo@utu.fi}{\texttt{ville.salo@utu.fi}} }
\date{}
\begin{document}
\maketitle
\begin{abstract}
We prove that the Post Correspondence Problem is undecidable for exactly
four pairs of words. We give a new simulation of cyclic tag systems by binary tag systems, using two equal-length encodings of each block of the tag word to control the positions of symbols in one appendant. These positions force every match in the resulting four-pair Post correspondence instance to start in the intended configuration, yielding undecidability for exactly four distinct pairs of nonempty binary words. We formalize the computable reduction and the resulting undecidability
theorem in Lean~4.35.0.
\end{abstract}

\section{Introduction}

A tile is a pair of finite words, one above the other. Assume we have enough tiles, and the task is to find out whether there exists a sequence of tiles such that the upper and lower words from left
to right are equal. A \emph{solution} occurs when these two concatenations agree. For
example, take the tiles
\[
  X=\begin{pmatrix}0\\01\end{pmatrix},
  \qquad
  Y=\begin{pmatrix}10\\0\end{pmatrix}.
\]
The sequence \(XY\) is a solution because \(0\cdot 10=01\cdot 0\).

The \emph{Post Correspondence Problem} (PCP) was originally defined by Emil Post \cite{post}. The problem asks whether a given list
has a solution of positive length. More explicitly, for pairs
\((u_1,v_1),\ldots,(u_k,v_k)\), it asks for non-empty list of indices \(i_1,\ldots,i_m\)
with \(m\geq 1\) such that
\[
  u_{i_1}\cdots u_{i_m}=v_{i_1}\cdots v_{i_m}.
\]
Denote the PCP($k$) the subproblem with exactly $k$ pairs. We prove here the following theorem. 

\begin{theorem}\label{thm:main}
The PCP(4) is undecidable for lists of words over binary alphabet.
\end{theorem}

The binary alphabet is not an issue here. Already Post in~\cite{post} used an encoding to binary alphabets. The main result is the undecidability on the case of only four pairs.

Ehrenfeucht, Karhum\"aki, and Rozenberg proved that the two-pair case
is decidable \cite{two}. Halava, Harju, and Hirvensalo later gave
another simpler proof \cite{halavaharjuhirvensalo}.
Neary's 2013 preprint claimed undecidability for four pairs
\cite{nearypre}. His published construction uses five pairs and
leaves the cases of three and four open \cite{neary}. Halava gives a
detailed verification of the five-pair result using a longer closing
tile suggested by Rote \cite{halava,rote}.

We use the Neary--Woods simulation of Turing machines by cyclic tag
systems \cite{nearywoods}, in the form of Halava's lemma
\cite[Section~2.1, Lemma~1]{halava}, which yields a cyclic tag program
with a designated instruction that fires if and only if the simulated
machine halts. Neary's five-pair proof also proceeds through binary tag
systems \cite{neary}. We give a new simulation of cyclic tag systems by
binary tag systems tailored to a four-pair reduction. Two equal-length
encodings of each block of the tag word allow us to control the positions of
selected symbols in one appendant while preserving the simulated
computation. The four-pair construction uses these positions to force
every match to begin in the intended initial configuration, and a match
exists if and only if the simulated computation halts.

Section~\ref{sec:compiler} constructs the restricted binary tag systems
used in the reduction. It shows how to simulate a cyclic tag program
while arranging selected symbols in one appendant so that the four-pair
construction can recover the intended initial word. 
Section~\ref{sec:fourtiles} defines the four pairs and shows how a
halting tag computation gives rise to a PCP solution. Groups of tiles
encode successive tag steps, with the unmatched suffix recording the
current tag word. Section~\ref{sec:converse} proves the reverse implication.
It shows that every PCP solution splits into groups of the required form,
starts from the intended word, and encodes a tag computation that halts.

The companion Lean~4.35.0 development \cite{halavasalo-pcp4-lean}
formalizes the computable reduction and the resulting undecidability
theorem. It reduces the Turing-machine halting problem to PCP for
exactly four distinct pairs of nonempty binary words, using the cyclic
tag construction from Halava's PCP(5) formalization \cite{halavalean}.

\begin{runningexample}[The source machine]
Take the initial state \(q\), the halting state \(q_H\), and the tape
alphabet \(\{a,b,\square\}\). In state \(q\), the machine keeps the
scanned symbol and moves right. Its new state is \(q_H\) on \(b\) and
\(q\) on \(a\) or \(\square\). An empty input begins on a blank.
On input \(aab\) the successive scanned symbols are \(a,a,b\),
so the machine halts after three steps.

For this particular machine, a two-state binary clockwise machine suffices.
On a nonempty input, place its letters on a circle starting at the first
letter and encode \(a,b\) as \(0,1\). A step removes the scanned bit
and places the same bit at the rear, advancing clockwise. In state
\(1\) the next state is \(1\) on \(0\) and \(2\) on \(1\),
where state \(2\) is terminal. Use a single \(0\) for the empty input.
The first scan finds the first \(b\) if one exists. If the input has
no \(b\), the clockwise machine keeps scanning zeros, while the
original machine eventually scans only blanks. Thus the direct clockwise
machine preserves halting for every input to this scanner. For \(aab\)
its configurations are
\[
 (1,001)\longrightarrow(1,010)\longrightarrow(1,100)
 \longrightarrow(2,001).
\]
This direct conversion is specific to the scanner. From the clockwise
machine onward we use the repaired PCP(5) cyclic-tag construction in
\cite[Section~2.1]{halava}, then the guarded tag and four-pair constructions.
\end{runningexample}

\section{The restricted binary tag systems}\label{sec:compiler}
Let \(\Sigma\) be a finite alphabet. A word over \(\Sigma\) is a finite
sequence of symbols from \(\Sigma\). We write \(\Sigma^*\) for the set
of all words over \(\Sigma\), including the empty word \(\varepsilon\).
The length of a word \(V\), denoted by \(|V|\), is the number of symbols
in \(V\). Concatenation is written by juxtaposition.

A word \(U\) is a prefix of \(V\) if \(V=UX\) for some
\(X\in\Sigma^*\), and a suffix of \(V\) if \(V=XU\) for some
\(X\in\Sigma^*\). It is a factor of \(V\) if \(V=XUY\) for some
\(X,Y\in\Sigma^*\).

We number symbol positions from zero. If \(|V|=n\), its symbols occupy
positions \(0,\ldots,n-1\). For \(0\le i\le j\le n\), the slice
\(V[i:j]\) is the factor of length \(j-i\) formed by the symbols at
positions \(i\) through \(j-1\). In particular, \(V[i:i]=\varepsilon\).
We write \(V[:j]=V[0:j]\) for the prefix of length \(j\) and
\(V[i:]=V[i:n]\) for the suffix of length \(n-i\). Thus
\(V[n:]=\varepsilon\).

A \emph{binary tag system} is a word rewriting system specified by
a two-letter alphabet \(\{b,c\}\), a deletion number \(d\ge 2\), and a
rule \(R\) that assigns a word \(R(x)\), called the \emph{appendant},
to each letter \(x\in\{b,c\}\). If the current word \(W\) has length
at least \(d\), the system reads its first letter \(W[0]\), deletes its
length-\(d\) prefix \(W[:d]\), and appends \(R(W[0])\) to the remaining
suffix \(W[d:]\). The resulting step is
\[
W \longmapsto W[d:]\,R(W[0]).
\]
The computation halts when the current word has length less than \(d\).

We use \(R(b)=b\) and \(R(c)=P=Ub\), where \(U\) is a word over
\(\{b,c\}\). Put \(k=d-1\). We take the suffix \(P[2k:]\) as the
initial word and impose the following conditions on \(P\):
\begin{equation}\label{eq:tag-guard}
 |P|=1+qk,\qquad q\in\mathbb{Z},\quad q\ge2,\qquad
 P[k-1]=c,\qquad P[jk-1]=b\quad (2\le j\le q).
\end{equation}
The initial word has length \(1+(q-2)k\). The change in length
on a step is \(-k\) or \((q-1)k\), and every appendant is nonempty
and ends in \(b\). By induction all reachable words end in \(b\)
and have positive length congruent to \(1\) modulo \(k\).
The only such length below \(d=k+1\) is \(1\), so the sole
reachable halting word is \(b\).

\subsection{The cyclic halt signal}

A \emph{cyclic tag program} is a list of \(p\ge 1\) appendants
\(\alpha_0,\ldots,\alpha_{p-1}\), each a finite binary word that
may be empty. A configuration is a pair \((i,w)\), where
\(0\le i<p\) is the current instruction index and
\(w\in\{0,1\}^{*}\) is the current word, read from left to right.
Set \(i'=(i+1)\bmod p\). For every binary word \(v\), the step
rules are
\[
  (i,0v)\longrightarrow(i',v),
  \qquad
  (i,1v)\longrightarrow(i',v\alpha_i).
\]
Each step deletes exactly one bit. A leading \(0\) leaves only the
unread suffix \(v\), while a leading \(1\) adds the current
instruction's appendant at the rear, behind \(v\). The index advances
in both cases and returns to zero after instruction \(p-1\).
The empty word admits no step.

We say that instruction \(h\) \emph{fires} on a step if the
configuration immediately before it is \((h,1v)\) for some \(v\).
The step deletes the leading \(1\), appends \(\alpha_h\), and
advances the index. This counts as a firing even when \(\alpha_h\)
is empty. A step from \((h,0v)\) advances the index without firing.
The \emph{first firing} of \(h\) is the earliest step of the
computation with pre-step configuration of the form \((h,1v)\).
The following lemma is from Neary \cite{neary}, we will use it in the form of {\cite[Section~2.1, Lemma~1]{halava}}. 

\begin{lemma}\label{lem:source}
	Given a Turing machine \(M\) and an input \(y\), one can effectively
	construct a cyclic tag program with \(p\) instructions, a nonempty
	initial word \(w_0\) at instruction index zero, and an index
	\(0<h<p\). The cyclic tag computation from \((0,w_0)\) fires
	instruction \(h\) if and only if \(M\) halts on \(y\). If \(M\) runs
	forever on \(y\), the cyclic tag computation takes infinitely many
	steps. If the configuration immediately before the first firing
	of \(h\) is \((h,1v)\), then \(h\) does not fire during the next
	\(|v|\) steps.
\end{lemma}

At the first firing of \(h\), the cyclic tag program deletes the
leading \(1\) and appends \(\alpha_h\) after the remaining word \(v\).
If we replace \(\alpha_h\) by another word, the resulting word still
begins with \(v\), and the instruction index still advances to
\((h+1)\bmod p\). Each of the next \(|v|\) steps then reads and
deletes one letter of \(v\), in order. Any words appended during
these steps occur after the unread letters of \(v\). Since the
instruction index advances by one modulo \(p\) at each step, those
steps read the same letters at the same instruction indices as in
the original computation. In particular, instruction \(h\) still
does not fire while any letter of \(v\) is being read.

\begin{runningexample}[The cyclic tag computation]
There are \(N=2\) numbered clockwise states. The compiler uses
\[
 z=30N+61=121,\qquad p=2z=242,\qquad h=30N+20=80.
\]
Write \([n;t_1,\ldots,t_j]\) for the length-\(n\) binary word whose
ones are at the listed zero-based positions. A list with no positions
denotes \(0^n\). The seed at instruction zero is
\[
 w_0=[242;50]\,[242;1]\,[242;1]\,[242;2]\,[121;0]^4.
\]
The first factor represents state \(1\), the next three factors
represent \(001\), and the four final factors are the counters.
The seed has length \(1452\). Appendix~\ref{app:table} specifies
every appendant using the same length-and-positions representation.
In particular, \(\alpha_{45}=\alpha_{46}=[242;0,121]\) are the
repaired rows.

To reproduce the cyclic trace, remove one bit at step \(n\), append
\(\alpha_{n\bmod242}\) if that bit is \(1\), and advance to step
\(n+1\). The table lists sampled steps whose leading bit is \(1\).
The step number counts completed steps before the bit is read.
\begin{center}
\begin{tabular}{rrr}
\toprule
Step number & Instruction & Word length before read \\
\midrule
50     & 50 & 1402 \\
243    & 1  & 1461 \\
485    & 1  & 1461 \\
728    & 2  & 1460 \\
968    & 0  & 1462 \\
49685  & 75 & 1740 \\
49925  & 73 & 1621 \\
50167  & 73 & 1621 \\
50580  & 2  & 1450 \\
50900  & 80 & 1372 \\
\bottomrule
\end{tabular}
\end{center}
The last row is the first firing of \(h\), and it is the 220th
read of a \(1\). Immediately before it the word is \(1v\), where
\[
 v=[1371;161,282,403,524,646,888,1131].
\]
The positions of the ones in \(v\) give the instruction indices
\(0,121,0,121,1,1,2\), respectively, when the next instruction is
\(81\). Hence none fires \(h\). These cyclic data were computed from
the repaired Lean compiler \cite{halavalean} and the firing trace was checked by replay
of the resulting table.
\end{runningexample}

\subsection{The guarded halting problem}

The guard in~\eqref{eq:tag-guard} forces the PCP opening.
After rotating \(P\) to \(Q=bU\), \(Q[k]=c\) permits the intended
opening. A group that brings a shorter bottom row up to or past
the top must append \(Q\) and align its final top \(c\) with
\(Q[jk]=b\) for some \(j\ge 2\) (Lemma~\ref{lem:no-deficit}).
The next lemma constructs \(P\) to enforce the guard while
simulating the cyclic program.

As in Neary's PCP(5) construction \cite{neary}, we use blocks to
store the cyclic appendants \(\alpha_i\) in the tracks of the long
appendant \(P=Ub\). The four-pair reduction also requires the
positional guard in~\eqref{eq:tag-guard}. To enforce it, we give
each block type two variants of the same length. The variants
place the \(c\) in the corresponding token two positions apart,
so at least one choice avoids the forbidden residue class. This
choice preserves the block type, the block length, and the exit
offset. Exact padding lets us fill each track to the required
length, and a dedicated startup track encodes the initial cyclic
word.

\begin{lemma}\label{lem:tag}
	Given a Turing machine \(M\) and an input \(y\), one can effectively
	construct a deletion number \(d\ge 2\) and an appendant \(P\)
	satisfying~\eqref{eq:tag-guard}, with \(k=d-1\), such that the
	binary tag system with rules \(R(b)=b\) and \(R(c)=P\), started
	from \(P[2k:]\), halts if and only if \(M\) halts on \(y\).
\end{lemma}

\begin{proof}
	Apply Lemma~\ref{lem:source} to \(M\) and \(y\). Let
	\(\alpha_0,\ldots,\alpha_{p-1}\) be the resulting cyclic appendants,
	let \(w_0\) be the initial word at instruction index zero, and let
	\(h\) be the designated instruction that fires if and only if \(M\)
	halts on \(y\).
	
	We first construct \(d\) and \(P\). We then verify that the tag
	computation from \(P[2k:]\) follows the prescribed block traversals
	and halts exactly when the cyclic computation fires \(h\).
	
	\medskip
	\noindent\textbf{1. Blocks and instruction offsets.}
	
	Take \(d=24p\) and \(k=d-1\). Since \(0<h<p\), we have \(d\ge48\).
	The appendant \(P\) will have length \(sd\), where
	\(s\equiv1\pmod{k}\). We choose \(s\) in Part~2. View \(P\) as
	an array of \(s\) rows and \(d\) columns, numbered from zero.
	Column \(j\), which we call \emph{track \(j\)}, consists of the
	positions \(j,d+j,\ldots,(s-1)d+j\). A sample in row \(\rho\)
	of track \(j\) reads \(P[\rho d+j]\).
	
	The guard in~\eqref{eq:tag-guard} requires a \(c\) at position
	\(d-2\) and a \(b\) at every other position congruent to \(-1\)
	modulo \(k\). Since \(d\equiv1\pmod{k}\), a position
	\(\rho d+j\) belongs to this residue class precisely when
	\begin{equation}\label{eq:trackguard}
		\rho+j+1\equiv0\pmod{k}.
	\end{equation}
	
	A \emph{block} is a word over \(\{b,c\}\) used as a unit in the
	encoding. Let \(\phi\colon\{b,c\}^*\to\{b,c\}^*\) be the morphism
	given by \(\phi(b)=b\) and \(\phi(c)=P\). If successive tag steps
	read the letters of a word \(v\), their appendants concatenate to
	\(\phi(v)\). In particular, the word \(b^\lambda c b^{D-\lambda}\)
	produces the block
	\[
	\phi\bigl(b^\lambda c b^{D-\lambda}\bigr)
	= b^\lambda P b^{D-\lambda}.
	\]
	We call \(b^\lambda c b^{D-\lambda}\) the \emph{token} for this
	block. A concatenation of tokens produces the corresponding
	concatenation of blocks.
	
	The table gives the five block types. We call the bit and padding
	blocks \emph{ordinary}. Each type has two variants. Increasing
	\(\lambda\) by two moves the \(c\) two positions to the right in the
	token and moves the copy of \(P\) two positions to the right in the
	block. The token length \(D+1\) and the block length \(sd+D\) are
	the same for both variants.
	
	\begin{center}
		\begin{tabular}{@{}lcl@{}}
			\hline
			Type & \(D\) & Choices for \(\lambda\) \\
			\hline
			Bit \(0\)        & \(3d+24\) & \(d+2,\ d+4\) \\
			Bit \(1\)        & \(3d+24\) & \(d+6,\ d+8\) \\
			Pad 1            & \(3d\)    & \(d+10,\ d+12\) \\
			Pad 2            & \(4d\)    & \(d+14,\ d+16\) \\
			Halt block \(H\) & \(3d+1\)  & \(d+1,\ d+3\) \\
			\hline
		\end{tabular}
	\end{center}
	
	Ordinary blocks have at least \(d\) padding letters on each side
	of \(P\). The leading padding length \(\lambda\) and the total
	block length are even for ordinary blocks and odd for \(H\).
	
	The \emph{entry offset} is the position of the first sampled letter
	measured from the start of a block. For cyclic instruction \(i\),
	we use the entry offset
	\[
	z_i=d-2-24i,\qquad 0\le i<p.
	\]
	These offsets range from \(22\) to \(d-2\). Starting at offset \(z_i\),
	the sample positions in the block are \(z_i,z_i+d,z_i+2d,\ldots\),
	up to the end of the block. Subtracting the block length \(sd+D\)
	from the first sample position beyond the block gives the offset
	\((z_i-D)\bmod d\), where the residue is taken in
	\(\{0,\ldots,d-1\}\). For a bit block this is
	\(z_{(i+1)\bmod p}\), since \(D\equiv24\pmod d\). For a padding block
	it is \(z_i\), since \(D\equiv0\pmod d\). Part~3 verifies that the
	tag computation can carry out these traversals.
	
	Inside the copy of \(P\), the sample positions are measured from
	the start of that copy, at position \(\lambda\) of the block. Thus
	an ordinary variant entered at offset \(z_i\) reads track
	\[
	j=(z_i-\lambda)\bmod d.
	\]
	For a fixed variant, the \(p\) offsets are distinct modulo \(d\),
	so distinct instructions use distinct tracks. For different
	ordinary variants, the track indices are distinct modulo \(24\).
	Indeed, every \(z_i\) is congruent to \(22\) modulo \(24\), while
	the eight ordinary choices of \(\lambda\) have distinct residues
	\(2,4,\ldots,16\) modulo \(24\). All the resulting tracks are even,
	and none is track \(d-2\), whose residue modulo \(24\) is \(22\).
	We can therefore prescribe a separate track for each instruction
	and ordinary variant.
	
	For example, take \(p=2\), so \(d=48\) and \(z_0=46\). The two
	bit-\(1\) variants have leading padding lengths \(54\) and \(56\).
	Both sample position \(46\) in the padding and position \(94\)
	inside \(P\). The latter sample is at position \(40\) or \(38\)
	relative to the start of \(P\), so the variants read tracks
	\(40\) and \(38\), respectively. Both blocks have length
	\(48s+168\) and give the same next entry offset,
	\((46-168)\bmod48=22=z_1\).
	
	\medskip
	\noindent\textbf{2. Construction of \(P\).}
	
	An ordinary block entered at offset \(z_i\) gives \(s\) samples
	from its copy of \(P\). Let \(\ell\) and \(r\) count the samples
	from the leading and trailing padding, respectively. Then
	\[
	\ell=\left\lfloor\frac{\lambda+d-1-z_i}{d}\right\rfloor,
	\qquad
	r=\left\lfloor\frac{D+d-1-z_i}{d}\right\rfloor-\ell.
	\]
	The first expression counts samples at positions below \(\lambda\).
	For every ordinary variant, \(z_i<\lambda<z_i+d\), so the first
	sample lies in the leading padding and the second inside \(P\).
	Thus \(\ell=1\). The second expression subtracts the \(s\) samples
	in \(P\) and the \(\ell\) leading samples from the total. Since
	\(D\le4d\), both \(\ell\) and \(r\) are at most four. The sampled
	word of length \(s+\ell+r\) starts with \(\ell\) copies of \(b\)
	and ends with \(r\) copies of \(b\). Its middle \(s\) letters
	specify the track.
	
	For a bit-\(1\) block at instruction \(i\ne h\), prescribe the
	tokens for the bits of \(\alpha_i\), in order. For a bit-\(1\)
	block at instruction \(h\), prescribe one \(H\) token. For a
	bit-\(0\) block or a padding block, prescribe no bit or halt tokens.
	In each case put a pad-1 token at each end of the list, and reserve
	space for filler pads immediately before the final pad-1 token.
	For startup, prescribe the tokens for the bits of \(w_0\) with
	the same two end pads and space for filler pads.
	
	The pad tokens have lengths \(L_1=3d+1\) and \(L_2=4d+1\).
	These lengths are coprime, since \(L_2-L_1=d\) and
	\(\gcd(L_1,d)=1\). Every integer \(N\ge(L_1-1)L_2\) is a
	nonnegative combination of \(L_1\) and \(L_2\). To see this,
	choose \(v\in\{0,\ldots,L_1-1\}\) with
	\(vL_2\equiv N\pmod{L_1}\). Then \(N-vL_2\) is a nonnegative
	multiple of \(L_1\).
	
	Let \(K\) be the maximum length of the prescribed token words,
	including the startup word and the two end pads in each list.
	Choose \(s\equiv1\pmod{k}\) so that
	\[
	s\ge2d+3,\qquad s-1\ge K+(L_1-1)L_2.
	\]
	For each ordinary track, fill the difference between the prescribed
	length and the target \(s+\ell+r\) with pad tokens. For startup,
	use target length \(s-1\). The bound on \(s\) guarantees that each
	difference can be filled exactly. In both variants of the end
	pads, at least \(d\) copies of \(b\) precede and follow the \(c\).
	Thus the first \(\ell\) and last \(r\) letters of each ordinary
	sampled word are \(b\), and every candidate position for a \(c\)
	lies inside the track.
	
	Now choose the variant of each token. In an ordinary sampled
	word, a token whose \(c\) occurs at position \(t\) places that
	letter in row \(t-\ell\) of track \(j\).
	Equation~\eqref{eq:trackguard} excludes one residue class for \(t\)
	modulo \(k\). The two variants give positions that differ by two.
	Since \(k=d-1\ge47\), at most one of these positions is excluded.
	The token lengths are independent of the chosen variants, so
	choosing one variant leaves the candidate positions of all other
	tokens unchanged.
	
	For instance, on track \(40\) in the example in Part~1, suppose
	the first bit to append is \(0\). The initial pad-1 token has
	length \(145\). The two bit-\(0\) tokens put their \(c\)'s at
	sampled positions \(195\) and \(197\). Removing the single leading
	sample puts these positions in rows \(194\) and \(196\). Row
	\(194\) is forbidden because \(194+40+1=5\cdot47\). The second
	variant puts the \(c\) in the allowed row \(196\).
	
	The initial word \(P[2k:]=P[2d-2:]\) begins at row \(1\) of
	track \(d-2\). Set row \(0\) of that track to \(c\) and fill
	rows \(1,\ldots,s-1\) with the startup token word. A \(c\) at
	position \(t\) of this word is stored in row \(t+1\). Apply
	\eqref{eq:trackguard} with this row to choose the variant of each
	startup token in the same way.
	
	Fill all remaining tracks with \(b\)'s. In particular, every
	odd track consists entirely of \(b\)'s, and \(P\) ends in \(b\)
	because its last letter belongs to track \(d-1\). The length
	\(sd\) is \(1\) modulo \(k\), and our bound on \(s\) gives
	\(q=(sd-1)/k\ge2\). The chosen variants enforce all the required
	\(b\)'s in \eqref{eq:tag-guard}, and row \(0\) of track \(d-2\)
	supplies the required \(c\). All choices are effective. We can
	choose any \(s\) satisfying the displayed bounds and congruence,
	compute the padding counts using the modular construction above,
	and take the first allowed variant of each token.
	This completes the construction of \(d\) and \(P\).
	
	\medskip
	\noindent\textbf{3. Legal traversal and startup.}
	
	Suppose the current word is \(X[z:]V\), where \(X\) is the block
	being entered at offset \(z\), and \(V\) is the word that follows
	it. Let \(n\) be the number of sample positions \(z+jd<|X|\)
	with \(j\ge0\), and let \(v\) be the word read at these positions.
	Put \(z'=z+nd-|X|\), so \(0\le z'<d\).
	
	Before the \((j+1)\)-st step, for \(0\le j<n\), the current
	word is
	\[
	X[z+jd:]\,V\,\phi(v[0:j]).
	\]
	Indeed, each of the first \(n-1\) deletions stays within \(X\),
	and each appendant is added after \(V\) and the preceding
	appendants. On the last step, the deletion consumes the rest
	of \(X\) and a prefix of length \(z'\) of
	\(V\phi(v[0:n-1])\). If \(n-1\ge z'\), that prefix exists even
	when \(V\) is empty, because each preceding step appended at
	least one letter. After appending the output of the last step,
	the current word is
	\begin{equation}\label{eq:traverse}
		\bigl(V\phi(v)\bigr)[z':],
		\qquad z'=(z-|X|)\bmod d.
	\end{equation}
	Every full block has at least \(s\) samples for each entry offset
	\(0\le z<d\), since its copy of \(P\) has length \(sd\).
	Thus \(n-1\ge s-1\ge d-1\), which makes the traversal legal for
	every full block and every such offset.
	
	For startup, take \(X=P\), \(z=2d-2\), and \(V=\varepsilon\).
	The \(s-1\) samples are the letters in rows \(1,\ldots,s-1\)
	of track \(d-2\). Here \(z'=d-2\), and the \(s-2\) appendants
	preceding the last step suffice for the final deletion. The
	samples produce the padded block encoding of \(w_0\), and
	\eqref{eq:traverse} places the first read in its first block
	at offset \(z_0=d-2\).
	
	During ordinary operation each traversal produces at least the
	two end pads. Every full block has length greater than \(d\).
	Thus the prefix of length \(z'<d\) in \eqref{eq:traverse}
	lies in the first block of \(V\) if a block is already waiting,
	and in the first newly produced block otherwise. In either
	case the next step enters that block at offset \(z'\).
	
	\medskip
	\noindent\textbf{4. Simulation and nonhalting.}
	
	At a block boundary, represent the current tag word as the
	suffix of the first block at offset \(z_i\), followed by whole
	blocks. The represented cyclic configuration has instruction
	index \(i\) and a word obtained by reading the bit types in
	order and omitting the padding blocks. Startup gives the
	configuration \((0,w_0)\).
	
	Traversing a padding block produces only pads and preserves
	\(z_i\), so it leaves the represented configuration unchanged.
	Traversing a bit block advances the offset to
	\(z_{(i+1)\bmod p}\). A bit-\(0\) block produces no new bits,
	and a bit-\(1\) block at instruction \(i\ne h\) produces the
	bits of \(\alpha_i\). By \eqref{eq:traverse}, the block just
	traversed is removed, and the new blocks are placed after all
	waiting blocks. These operations give exactly the cyclic
	step on the represented word. This proves the simulation
	invariant up to the first firing of \(h\).
	
	Whenever a bit is present in the represented word, its block
	reaches the front after finitely many traversals. Each traversal
	removes one block ahead of it and adds new blocks behind it.
	If \(M\) runs forever, Lemma~\ref{lem:source} gives infinitely
	many cyclic steps and no firing of \(h\). The simulation
	therefore gives arbitrarily long legal prefixes of the
	deterministic tag computation, which consequently runs forever.
	
	\medskip
	\noindent\textbf{5. The halt signal and termination.}
	
	Suppose \(M\) halts on \(y\). At the first firing of \(h\), the
	bit-\(1\) block produces a single halt block \(H\), surrounded
	by pads. If \(1v\) is the cyclic word just before that firing,
	the blocks ahead of \(H\) encode the old suffix \(v\) together
	with padding. As those blocks are traversed, each bit block
	advances the instruction index once, while each pad leaves it
	unchanged. The bits of \(v\) are therefore read at the same
	instruction indices as in the original cyclic computation.
	Lemma~\ref{lem:source} excludes a second firing during those
	\(|v|\) cyclic steps. The traversals ahead of \(H\) thus
	produce only ordinary blocks, which are appended behind \(H\).
	After finitely many traversals, \(H\) reaches the front with
	only ordinary blocks waiting behind it.
	
	The entry offset of \(H\) is even and its leading padding length
	is odd. Since \(d\) is even, \(H\) reads an odd track of \(P\),
	so every sample, including those in the padding, is \(b\).
	By~\eqref{eq:traverse}, the odd length of \(H\) makes the next
	entry offset odd. Each remaining ordinary block has even leading
	padding length and even total length. It therefore reads an odd
	track, appends only \(b\)'s, and leaves the offset odd. Part~3
	guarantees that all these traversals are legal.
	
	After the finite list of remaining blocks has been consumed,
	the current word consists entirely of \(b\)'s. The length
	invariant gives its length as \(1+ak\) for some \(a\ge0\).
	On an all-\(b\) word, each legal step deletes \(d\) letters
	and appends one \(b\), shortening the word by \(k\). After
	exactly \(a\) further steps, the current word is \(b\) and the
	computation halts. Together with Part~4, this proves that the
	binary tag computation from \(P[2k:]\) halts if and only if
	\(M\) halts on \(y\).
\end{proof}

\begin{runningexample}[The guarded binary tag system]
Use tag letters \(b,c\), deletion number \(d=24p=5808\),
and \(k=d-1=5807\). The tag appendants are \(R_b=b\) and \(R_c=P\).
The following rules specify the entire word \(P\) in compressed form.

\paragraph{Tokens, padding, and variants}
For a type with parameters \(D,\delta\), token variant \(e\in\{0,1\}\)
is
\[
 b^{d+\delta+2e}\ c\ b^{D-d-\delta-2e}.
\]
The physical block it appends is obtained by replacing the single
\(c\) by \(P\). Its length is \(|P|+D\). Denote pad types by
\(J_1,J_2\), and denote the halt type by \(H\).
\begin{center}
\begin{tabular}{lrrr}
\toprule
Type & \(D\) & \(\delta\) & Token length \\
\midrule
Bit \(0\) & 17448 & 2  & 17449 \\
Bit \(1\) & 17448 & 6  & 17449 \\
\(J_1\)   & 17424 & 10 & 17425 \\
\(J_2\)   & 23232 & 14 & 23233 \\
\(H\)     & 17425 & 1  & 17426 \\
\bottomrule
\end{tabular}
\end{center}
The designated token list on a track has the form
\[
 J_1\ \mathcal{L}\ J_1^{A}\ J_2^{B}\ J_1,
\]
where \(\mathcal{L}\) is the required content and the exponents count
tokens, each with its own variant. Put \(L_1=17425\), \(L_2=23233\).
For a target length \(m\), set \(F=m-2L_1-|\mathcal L|_{\rm tok}\),
where \(|\mathcal L|_{\rm tok}\) is the sum of its token lengths.
Choose
\[
 B=(F\cdot17422)\bmod17425,\qquad
 A=(F-BL_2)/L_1.
\]
Here \(17422L_2\equiv1\pmod{L_1}\).
The longest unpadded requirement, including its two end pads, is
the seed's \(2L_1+1452\cdot17449=25\,370\,798\).
The least \(s\equiv1\pmod{k}\) satisfying both size bounds in
the manuscript is
\[
 s=430\,188\,368,\qquad
 |P|=sd=2\,498\,534\,041\,344=1+430\,262\,449k.
\]
In particular \(s-1\ge 25\,370\,798+(L_1-1)L_2\).
This makes all the filler counts nonnegative.

\paragraph{Constructing and reading the tracks}
View \(P\) as \(s\) rows of \(d\) letters, read row by row.
All row and column indices start at zero. An instruction \(i\)
has entry offset \(z_i=d-2-24i\).
For every ordinary input block type \(t\in\{0,1,J_1,J_2\}\)
and variant \(e\), define
\[
 \begin{aligned}
 \lambda&=d+\delta_t+2e,& j&=(z_i-\lambda)\bmod d,\\
 \ell&=\left\lfloor\frac{\lambda+d-1-z_i}{d}\right\rfloor,&
 m&=s+\left\lfloor\frac{D_t+d-1-z_i}{d}\right\rfloor .
 \end{aligned}
\]
The leading padding supplies \(\ell\) samples and the block
supplies \(m\) samples in all. The next \(s\) samples after
the leading padding come from column \(j\).
The \(8p=1936\) ordinary columns are distinct.
For type \(1\) at \(i\ne h\), take \(\mathcal L\) to be the bit
tokens of \(\alpha_i\). For type \(1\) at \(h\), use the single token
\(H\). For all other types, \(\mathcal L\) is empty. Use length \(m\)
and the padding rule above, then place sampled positions
\(\ell,\ldots,\ell+s-1\) in column \(j\).

If a token starts at position \(u\) of this sample word, its
variant-zero \(c\) would be at position \(u+d+\delta_t\), where \(t\)
now denotes the output token type. Choose variant zero unless
\[
   (u+d+\delta_t-\ell)+j+1\equiv0\pmod{k}.
\]
In that case choose variant one. The shift by two prevents the
second position from being forbidden. The two end pads put every
\(c\) inside the column.

For the startup column \(j=d-2=5806\), put \(c\) at row zero.
Use \(\ell=-1\), target length \(s-1\), and \(\mathcal L\) equal
to the bit tokens of \(w_0\). Thus sample position \(u\) goes at
row \(u+1\). The filler counts here are
\[
   A=23\,108,\qquad B=93 .
\]
Set all unused columns to \(b\). The forbidden congruence is
precisely the condition that a position of \(P\) be \(-1\) modulo
\(k\), since \(d\equiv1\pmod{k}\). Thus the only \(c\) at such a
position is the required \(P[k-1]\). In particular all odd columns
are all \(b\), and \(P\) ends in \(b\). Counting one \(c\) per
token plus the initial guard gives \(47\,555\,878\) letters \(c\)
in \(P\).

\paragraph{From the seed to the drain}
The initial tag word is at \(P[2k:]\), of length
\(2\,498\,534\,029\,730\). Its first traversal samples the startup
column from row one to the last row. This appends the padded block
encoding of \(w_0\) and enters the first block at offset \(5806\).
The first sample \(c\) in this traversal is at sample index \(5818\),
in the first \(J_1\) token.

Every ordinary block traversal reads its designated sample word,
appends the corresponding physical blocks, and enters the next block
at offset \((z_i-D_t)\bmod d\). Bit blocks advance the instruction,
while pads preserve it. Keeping the bit variants in the cyclic
replay gives variant zero for the bit-\(1\) block at the first
firing. It is entered at \(z_{80}=3886\) and reads column \(3880\).
That column emits a variant-zero \(H\), with filler counts
\(A=24\,565\) and \(B=90\). The \(c\) in that \(H\) token is stored
at row \(23233\).

The block \(H\) goes behind all the unread bit blocks for \(v\).
Every bit in \(v\) advances the instruction, and no pad changes it.
Therefore \(H\) is entered at instruction
\[
 (80+1+1371)\bmod242=0
\]
and offset \(5806\). The leading padding of \(H\) has length
\(5809\), so it samples column \((5806-5809)\bmod5808=5805\).
That column contains only \(b\)'s. Since \(H\) has odd total length,
its exit offset is \(5805\), also odd. Each waiting ordinary block
preserves the odd offset parity and appends only \(b\)'s. Once these
blocks have been traversed, only \(b\)'s remain. Each legal step
shortens the word by \(5807\), and its length stays positive and
congruent to \(1\) modulo \(5807\). The computation therefore ends
at \(b\).
\end{runningexample}

\section{The four-pair instance and the forward implication}\label{sec:fourtiles}

Fix a deletion number \(d\) and an appendant \(P=Ub\) satisfying
\eqref{eq:tag-guard}, and put \(k=d-1\). Define \(Q=bU\) by moving
the final \(b\) of \(P\) to the front. Every letter of \(U\) thus
moves one position to the right, so \(Q[jk]=P[jk-1]\) for
\(1\le j\le q\). The guard on \(P\) becomes
\begin{equation}\label{eq:q-guard}
	Q[k]=c,\qquad Q[jk]=b\quad(2\le j\le q),\qquad |Q|=1+qk.
\end{equation}
The four-pair construction produces \(Q\) on the lower side of
a group that simulates the rule \(R(c)=P\). The suffix invariant
below accounts for the rotation by carrying one \(b\) across
group boundaries. The identity \(Qb=bP\) expresses this shift.

\subsection{Tiles and groups}

We first construct the tiles over the alphabet \(\{0,a,z\}\).
Define \(E(b)=0^k az\) and \(E(c)=a\), and extend \(E\) to words
by concatenation. The two codewords start with different symbols,
so at each codeword boundary the first symbol determines which
codeword to read. Every word in the image of \(E\) therefore has
a unique decoding.

The four tiles are
\[
\begin{array}{c|cc}
	& \text{top} & \text{bottom} \\ \hline
	D & E(b) & 0 \\
	C & a    & 0 \\
	B & E(b) & az \\
	A & a    & azE(U)
\end{array}
\]
We call \(D\) and \(C\) \emph{deletion tiles}, and \(B\) and \(A\)
\emph{production tiles}. A \emph{group} consists of \(k\) deletion
tiles followed by one production tile. For \(v\in\{b,c\}^k\) and
\(x\in\{b,c\}\), write \(G(v,x)\) for the group obtained by replacing
each \(b\) in \(v\) by \(D\) and each \(c\) by \(C\), then adding
\(B\) if \(x=b\) or \(A\) if \(x=c\).

The top of \(G(v,x)\) is \(E(vx)\), so it encodes \(k+1=d\) tag
letters. On the bottom, the deletion tiles contribute \(0^k\).
Either production tile begins with \(az\) on the bottom, completing
the codeword \(0^kaz=E(b)\) across the tile boundary. Tile \(B\)
ends there, so the bottom of \(G(v,b)\) is \(E(b)\). Tile \(A\)
contributes the additional word \(E(U)\), so the bottom of \(G(v,c)\)
is \(E(bU)=E(Q)\).

Let \(T_x\) denote the decoded bottom of \(G(v,x)\), and let
\(R_x=R(x)\) denote the tag appendant. Then
\[
(T_b,R_b)=(b,b),\qquad (T_c,R_c)=(Q,P).
\]
In both cases,
\begin{equation}\label{eq:rotation}
	T_x b=bR_x.
\end{equation}
For \(x=c\), this is the identity \(Qb=bP\); for \(x=b\), both
sides are \(bb\). The suffix invariant uses this identity to
relate the decoded bottom of each group to the corresponding
tag appendant.
\begin{lemma}\label{lem:groups}
	Every solution of the four-tile instance factors uniquely into groups.
	For any sequence of groups, the concatenated top and bottom words
	are equal if and only if their decodings under \(E\) are equal.
\end{lemma}

\begin{proof}
	Consider a solution of the four-tile instance. Every tile has a
	top word ending in \(a\) or \(z\), so the common word ends in one
	of these symbols. A deletion tile has bottom word \(0\).
	Consequently, the last tile is a production tile.
	
	The bottom word of each production tile begins with \(az\).
	Because the rows agree, this \(az\) aligns with an occurrence of
	\(az\) in the top row. The top row is a concatenation of codewords
	\(E(b)=0^kaz\) and \(E(c)=a\). An occurrence of \(az\) cannot cross
	a codeword boundary, since every codeword starts with \(0\) or \(a\).
	Thus the aligned \(az\) is the final two letters of an \(E(b)\).
	The maximal run of zeros immediately before it has length exactly
	\(k\), since any preceding codeword ends in \(a\) or \(z\).
	
	On the bottom row, the zeros immediately before the initial \(az\)
	of a production tile come from the consecutive deletion tiles
	that precede it. This run starts at the beginning of the row or
	immediately after the preceding production tile, whose bottom
	word ends in \(a\) or \(z\). Since the corresponding run on top
	has length \(k\), each production tile is preceded by exactly
	\(k\) deletion tiles. The production tiles therefore determine
	the group boundaries uniquely.
	
	For a sequence of groups \(G(v_1,x_1),\ldots,G(v_m,x_m)\),
	the group formulas give the concatenated rows as
	\[
	E(v_1x_1\cdots v_mx_m)
	\qquad\text{and}\qquad
	E(T_{x_1}\cdots T_{x_m}).
	\]
	Since \(E\) is injective, these rows are equal exactly when the
	two words inside \(E\) are equal.
\end{proof}

All four pairs have nonempty top and bottom words. The pairs
with top \(E(b)\) are \(D\) and \(B\), and those with top \(a\)
are \(C\) and \(A\). Within each of these two sets, the deletion
tile has bottom word beginning with \(0\), while the production
tile has bottom word beginning with \(a\). Hence the four pairs
are distinct.

To obtain a binary instance, encode each symbol by a two-bit word
using \(0\mapsto00\), \(a\mapsto01\), and \(z\mapsto10\). Apply
this code to both words of every pair. Since the code preserves
concatenation and can be decoded uniquely in consecutive two-bit
blocks, a sequence of tile indices is a solution of the binary
instance if and only if it is a solution of the three-letter
instance. The code also preserves pair distinctness and
nonemptiness. We use the three-letter presentation in the
rest of the proof.

\begin{runningexample}[The four binary pairs]
Let \(U=P[0:|P|-1]\). Use the two binary words
\[
   F_b=(00)^{5807}0110,\qquad F_c=01
\]
and let \(F\) extend this substitution by concatenation.
Here the letters \(b,c\) are tag letters. The resulting ordinary
binary PCP instance, in tile order \(D,C,B,A\), is
\[
 \begin{array}{c|cc}
 &\text{top}&\text{bottom}\\\hline
 D&F_b&00\\
 C&F_c&00\\
 B&F_b&0110\\
 A&F_c&0110F(U).
 \end{array}
\]
These expressions, the track formulas, and Appendix~\ref{app:table}
specify all eight words exactly. The two top words have lengths
\(11618\) and \(2\), respectively. The bottom of \(A\) has length
\[
 4+2\bigl((d+1)(|P|-1)-d\cdot47\,555\,878\bigr)
 =29\,027\,416\,083\,244\,130 .
\]
\end{runningexample}

\subsection{The suffix invariant}

At a group boundary, we work with the decoded rows. Two words
are \emph{prefix-comparable} if one is a prefix of the other,
including the case when they are equal. This condition is
necessary at every boundary of a solution, since the two rows
at that boundary are prefixes of the same final word.

Suppose the decoded bottom consists of the decoded top followed
by an unmatched suffix \(S\), where \(|S|\) is a positive multiple
of \(k\). The tag word represented by \(S\) is
\begin{equation}\label{eq:interpret}
	W=(Sb)[k:].
\end{equation}
In other words, we append one \(b\) to \(S\) and delete the first
\(k\) letters. The resulting word has length \(|S|-k+1\).
If \(|S|=k\), then \(W=b\), the halting word. If \(|S|\ge2k\),
then \(|W|\ge k+1=d\), so a tag step is legal.

\begin{lemma}\label{lem:continuation}
	Suppose the decoded bottom equals the decoded top followed by
	a suffix \(S\) of positive length divisible by \(k\), and let
	\(W=(Sb)[k:]\).
	\begin{enumerate}
		\item If \(|S|\ge2k\), there is a unique next group that preserves
		prefix comparability. Its decoded top is \(S[:d]\). After
		adding the group, the bottom again extends the top by a suffix
		\(S'\) of positive length divisible by \(k\), and the word
		represented by \(S'\) is the result of one tag step from \(W\).
		\item If \(|S|=k\), the unique next group that preserves prefix
		comparability is \(G(S,b)\). Adding it makes the decoded rows equal.
	\end{enumerate}
\end{lemma}

\begin{proof}
	Cancel the common decoded prefix. Adding \(G(v,x)\) leaves
	\(vx\) on top and \(ST_x\) on the bottom, where \(|vx|=d\).
	
	First suppose \(|S|\ge2k\). Since \(2k\ge d\), the entire top word
	\(vx\) must agree with the first \(d\) letters of \(S\). This
	determines \(v=S[:k]\) and \(x=S[k]=W[0]\). The group
	\(G(S[:k],x)\) exists and has the required top, which is a prefix
	of \(ST_x\). It is therefore the unique group preserving prefix
	comparability. Cancelling its top leaves the unmatched suffix
	\[
	S'=S[d:]T_x.
	\]
	Since \(|T_b|=1\) and \(|T_c|=1+qk\), the change in suffix length
	is \(-k\) for \(x=b\) and \((q-1)k\) for \(x=c\). In either case,
	\(|S'|\ge k\) and \(k\mid |S'|\).
	
	To identify the tag word represented by \(S'\), use
	\eqref{eq:rotation} to move the final \(b\) across \(T_x\).
	This gives
	\[
	S'b=S[d:]T_xb=S[d:]bR_x=(Sb)[d:]R_x.
	\]
	The prefix \((Sb)[d:]\) has length \(|S|-k\ge k\). Deleting the
	first \(k\) letters therefore leaves the appendant \(R_x\)
	intact and gives
	\[
	(S'b)[k:]=(Sb)[d+k:]R_x=W[d:]R_x.
	\]
	Since \(x=W[0]\), this is exactly one tag step from \(W\).
	
	Now suppose \(|S|=k\). The first \(k\) letters of \(vx\) must
	agree with \(S\), so \(v=S\). Its final letter \(x\) must agree
	with the first letter of \(T_x\). Both \(T_b\) and \(T_c\) begin
	with \(b\), so \(x=b\) and the group is \(G(S,b)\). Since
	\(T_b=b\), both rows after cancellation are \(Sb\), giving
	equality at this group boundary.
\end{proof}

\subsection{A halting computation gives a solution}

We begin with the group \(G(Q[:k],c)\). The guard
\(Q[k]=c\) in~\eqref{eq:q-guard} makes its decoded top
\(Q[:k]c=Q[:d]\), and its decoded bottom is \(Q\).
Cancelling the top leaves the unmatched suffix
\[
S_0=Q[d:],\qquad |S_0|=(q-1)k.
\]
The word represented by this suffix is the designated initial
tag word. Indeed, \(Qb=bP\) and \(d=k+1\) give
\[
(S_0b)[k:]=(Qb)[d+k:]=(bP)[2k+1:]=P[2k:].
\]

Suppose the tag computation from \(P[2k:]\) halts after \(n\)
steps. At each nonhalting word, the unmatched suffix has length
at least \(2k\), since its length is a positive multiple of \(k\)
and a suffix of length \(k\) represents the halting word \(b\).
Apply Lemma~\ref{lem:continuation} once for each of the \(n\) tag
steps. Each application adds a group and leaves a suffix
representing the next tag word.

The final tag word is \(b\), so the final unmatched suffix \(S\)
has length \(k\). Append the closing group \(G(S,b)\). Its decoded
top \(Sb\) consumes \(S\) and the single \(b\) contributed on the
bottom by the group itself. The decoded rows are now equal, so
the resulting sequence of tiles is a solution by
Lemma~\ref{lem:groups}. This also covers \(n=0\), when the opening
group is followed immediately by the closing group.

\subsection{Example}

Let \(d=3\) and \(P=\texttt{bccbbbb}\), so \(k=2\) and
\(Q=\texttt{bbccbbb}\). The initial tag word is
\(P[4:]=\texttt{bbb}\). One tag step deletes those three letters
and appends \(b\), so the computation halts. The corresponding PCP
solution consists of an opening group, one group for the tag step,
and a closing group. The table shows the decoded words contributed
by each group and the unmatched suffix after that group.

\begin{center}
	\begin{tabular}{@{}lccc@{}}
		\hline
		Group & \(\mathsf{DDA}\) & \(\mathsf{CDB}\) & \(\mathsf{DDB}\) \\
		\hline
		Top contribution     & \texttt{bbc}     & \texttt{cbb} & \texttt{bbb} \\
		Bottom contribution  & \texttt{bbccbbb} & \texttt{b}   & \texttt{b} \\
		Unmatched suffix \(S\) & \texttt{cbbb}  & \texttt{bb}  & \(\varepsilon\) \\
		Represented tag word \(W\) & \texttt{bbb} & \texttt{b} & --- \\
		\hline
	\end{tabular}
\end{center}

After the opening group \(\mathsf{DDA}\), the unmatched suffix is
\(S=\texttt{cbbb}\), which represents \(W=(Sb)[2:]=\texttt{bbb}\).
The next group, \(\mathsf{CDB}\), uses its two deletion tiles to
encode the first two letters \(\texttt{cb}\) of \(S\). Its production
tile encodes the next letter \(S[2]=W[0]=b\) on top and contributes
\(T_b=b\) on the bottom. This leaves the suffix \(\texttt{bb}\),
which represents the halting word \(b\).

The closing group \(\mathsf{DDB}\) uses its two deletion tiles to
encode the remaining suffix \(\texttt{bb}\). The final \(b\) on its
top agrees with the \(b\) that the group contributes on the bottom.
Thus the two decoded rows are equal:
\[
\texttt{bbc}\cdot\texttt{cbb}\cdot\texttt{bbb}
=
\texttt{bbccbbb}\cdot\texttt{b}\cdot\texttt{b}.
\]

\begin{runningexample}[A solution for the scanner]
Here is a recursive specification of a solution.
Write \(Q=bU\), and for a word \(v\) of length \(k\) write
\(G(v,x)\) for the group of \(k\) deletion tiles spelling \(v\)
(\(D\) for \(b\), \(C\) for \(c\)), then producer \(B\) for \(x=b\)
or \(A\) for \(x=c\). Begin with \(D^{5807}A\).
Indeed \(Q[0:k]=b^k\) and \(Q[k]=c\).
Set \(S_0=Q[d:]\), of length \(2\,498\,534\,035\,536\).
For each suffix \(S_j\) of length at least \(2k\), append
\(G(S_j[0:k],x_j)\), where \(x_j=S_j[k]\), and set
\[
 S_{j+1}=S_j[d:]T_{x_j},\qquad T_b=b,\quad T_c=Q .
\]
At length \(k\) append \(G(S_j,b)\) and stop. This prescription
uses only the words determined above.

To verify the solution, decode each group over \(\{b,c\}\). Its upper
word is \(v x\) and its lower word is \(T_x\). The opening group
leaves the lower suffix \(S_0\), which represents the initial tag
word \((S_0b)[k:]=P[2k:]\). At each recursive step, the next upper
word uses the first \(d\) letters of the lower suffix, and the next
lower word appends \(T_x\). Since \(T_xb=bR_x\), the new
interpretation \((S_{j+1}b)[k:]\) is one tag step from
\((S_jb)[k:]\). The drain proves that the recursion eventually
reaches \(|S_j|=k\), when the represented tag word is \(b\).
The final group has decoded top \(S_jb\) and bottom \(b\), so the
two rows meet. Binary encoding preserves their equality.
\end{runningexample}

\section{The converse: a PCP solution yields halting}\label{sec:converse}

Let a solution of the four-tile instance be given. By
Lemma~\ref{lem:groups}, it factors into groups \(G_1\cdots G_m\)
with \(m\ge1\). For \(0\le i\le m\), let \(t_i\) and \(\ell_i\)
be the lengths of the decoded top and bottom after \(i\) groups,
with \(t_0=\ell_0=0\). At each boundary, the two decoded rows are
prefixes of the same final word. Write
\(\Delta_i=\ell_i-t_i\) for the difference in their lengths.
In particular, \(\Delta_0=\Delta_m=0\).

Each group contributes \(d=k+1\) letters on top. On the bottom
it contributes one letter if it ends in \(B\), and \(1+qk\)
letters if it ends in \(A\). Thus
\begin{equation}\label{eq:balance}
	\Delta_i-\Delta_{i-1}
	=
	\begin{cases}
		-k     & \text{if \(G_i\) ends in \(B\)},\\
		(q-1)k & \text{if \(G_i\) ends in \(A\)}.
	\end{cases}
\end{equation}
In particular, each \(\Delta_i\) is a multiple of \(k\).

\begin{lemma}\label{lem:no-deficit}
	At every group boundary of a solution, the decoded bottom is at
	least as long as the decoded top.
\end{lemma}

\begin{proof}
	Suppose some boundary has negative balance. Since the final
	balance is zero, there is a first subsequent group whose ending
	balance is nonnegative. Let \(t\) and \(\ell\) be the decoded
	lengths just before this group. Its starting balance is negative,
	so \(t-\ell=rk\) for some \(r\ge1\). By~\eqref{eq:balance}, this
	group ends in \(A\), the only production tile that increases the
	balance.
	
	The last letter contributed on top is \(c\), at position \(t+k\)
	of the final decoded word. On the bottom, the group contributes
	\(Q\) starting at position \(\ell\). Since \(t+k\ge\ell\) and the
	new bottom length is at least the new top length \(t+k+1\),
	position \(t+k\) lies within this copy of \(Q\). Its position
	relative to the start of \(Q\) is
	\[
	t+k-\ell=(r+1)k.
	\]
	We have \(r+1\ge2\), and \((r+1)k<|Q|=1+qk\) implies
	\(r+1\le q\). The guard in~\eqref{eq:q-guard} therefore makes
	the bottom letter at that position \(b\). This contradicts the
	top letter \(c\), since both rows are prefixes of the same word.
\end{proof}

The first group must end in \(A\), since a first group ending in
\(B\) would have balance \(-k\). Its decoded bottom is \(Q\).
Its decoded top has length \(d\) and must be a prefix of \(Q\),
so it is \(Q[:d]=Q[:k]c\). Thus the first group is precisely
\(G(Q[:k],c)\), the opening group used in the forward direction.
Its balance is \((q-1)k>0\), and its unmatched suffix represents
the designated initial word \(P[2k:]\).

Let \(j>1\) be the first index with \(\Delta_j=0\). Such an index
exists because the final balance is zero. At each boundary from
\(1\) to \(j-1\), the decoded bottom extends the top by a suffix
whose length is a positive multiple of \(k\). By~\eqref{eq:balance},
the group \(G_j\) must end in \(B\), and the suffix immediately
before it has length \(k\). At each earlier positive boundary
the suffix has length at least \(2k\). Otherwise its length would
be \(k\), and Lemma~\ref{lem:continuation} would force equality
at the next group, contrary to the choice of \(j\).

Starting from the suffix after \(G_1\), apply the long-suffix
case of Lemma~\ref{lem:continuation} to each of the groups
\(G_2,\ldots,G_{j-1}\). Each of these groups gives one legal tag
step. The resulting computation starts at \(P[2k:]\) and reaches
\(b\) at the boundary immediately before \(G_j\), where the
unmatched suffix has length \(k\). Hence the tag computation
halts. The argument uses only the groups through the first
boundary of equality, so it also applies to solutions that
continue beyond that boundary.

\begin{runningexample}[Recovering the halting computation]
For the scanner instance, the converse forces the opening group
\(D^{5807}A\). Its balance is \(2\,498\,534\,035\,536\), the length
of \(S_0\), and its represented word is \(P[2k:]\).
Until the first equality, each successive group is forced by the
current suffix, exactly as in the recursion above. The last
positive balance is \(k=5807\), so its represented word is \(b\).
At that boundary the next group closes the solution. Thus the
groups up to the first equality recover the halting computation
from the startup traversal through the drain.
\end{runningexample}

\begin{proposition}\label{prop:pcpbridge}
	The four distinct binary pairs constructed from a tag system
	satisfying~\eqref{eq:tag-guard} admit a PCP solution if and only
	if the tag computation from \(P[2k:]\) halts.
\end{proposition}

\begin{proof}
	A halting tag computation gives a solution of the three-letter
	instance by the forward construction, and any solution of that
	instance gives a halting tag computation by the converse above.
	The two-bit code carries solutions in both directions because it
	preserves concatenation and is injective.
\end{proof}

We are now ready to give a proof to our main result, Theorem~\ref{thm:main}.

\begin{proof}[Proof of Theorem~\ref{thm:main}]
	Given a Turing machine \(M\) and its input \(y\),
	Lemma~\ref{lem:tag} effectively constructs the required
	binary tag system. Remove the final \(b\) of \(P\) to obtain
	\(U\), form the four tiles of Section~\ref{sec:fourtiles}, and
	apply the two-bit code. This gives four distinct pairs of
	nonempty binary words.
	
	By Proposition~\ref{prop:pcpbridge}, the resulting instance
	has a solution if and only if the tag computation from
	\(P[2k:]\) halts. By Lemma~\ref{lem:tag}, this holds if and
	only if \(M\) halts on \(y\). A decision procedure for PCP on
	such four-pair instances would therefore decide the
	Turing-machine halting problem.
\end{proof}

\section*{Acknowledgements}

The construction underlying our reduction to four-pair PCP was
found by OpenAI's ChatGPT. We also used ChatGPT to explore alternative
reductions, develop and review the proof, search for counterexamples,
and draft and revise substantial portions of the manuscript and its
companion Lean formalization \cite{halavasalo-pcp4-lean}. We reviewed and revised the manuscript and  prepared it for submission.

\section*{Lean formalization}

The companion Lean 4.35.0 development formalizes the computable
reduction to the four-pair Post Correspondence Problem and the
resulting undecidability theorem \cite{halavasalo-pcp4-lean}.
It uses the cyclic tag source from Halava's PCP(5) formalization
\cite{halavalean}.

\bibliographystyle{plainurl}
\bibliography{PCP4_references}

@inproceedings{neary, 
  author    = {Neary, T.},
  title     = {Undecidability in binary tag systems and the {Post} correspondence problem for five pairs of words},
  booktitle = {{STACS} 2015},
  series    = {{LIPIcs}},
  volume    = {30},
  pages     = {649--661},
  year      = {2015},
  doi       = {10.4230/LIPIcs.STACS.2015.649},
  url       = {https://doi.org/10.4230/LIPIcs.STACS.2015.649}
}

@InProceedings{nearywoods,
	author={Neary, T. and Woods, D.},
	title={P-completeness of Cellular Automaton Rule 110},
	booktitle={{ICALP} 2006},
 series    = {{LNCS}},
 volume    = {4051},
	year={2006},
	publisher={Springer Berlin Heidelberg},
	pages={132--143},
  doi       = {10.1007/11786986_13},
url       = {https://doi.org/10.1007/11786986_13}
}

@article{halavaharjuhirvensalo,
	author  = {Halava, V. and Harju, T. and Hirvensalo, M.},
	title   = {Binary (generalized) {Post} Correspondence Problem},
	journal = {Theoretical Computer Science},
	volume  = {276},
	number  = {1--2},
	pages   = {183--204},
	year    = {2002},
	doi     = {10.1016/S0304-3975(01)00157-8}
}

@misc{halava,
	author        = {Halava, V.},
	title         = {A detailed verification of {Neary}'s {PCP(5)} construction},
	year          = {2026},
	eprint        = {2611.29559v2},
	archivePrefix = {arXiv},
	primaryClass  = {cs.FL},
	url           = {https://arxiv.org/abs/2611.29559v2}
}

@article{post,
  author  = {Post, E. L.},
  title   = {A variant of a recursively unsolvable problem},
journal = {Bull. Amer. Math. Soc.},  
volume  = {52},
  pages   = {264--268},
  year    = {1946},
  doi     = {10.1090/S0002-9904-1946-08555-9},
  url     = {https://doi.org/10.1090/S0002-9904-1946-08555-9}
}

@misc{halavalean,
	author       = {Halava, V.},
	title        = {{Lean} Formalization of {PCP}(5) Undecidability},
	year         = {2026},
	howpublished = {Zenodo},
	note         = {Version 1.0.0},
	doi          = {10.5281/zenodo.24778217},
	url          = {https://doi.org/10.5281/zenodo.24778217}
}

@inproceedings{rote,
  author    = {Rote, G.},
  title     = {Probabilistic finite automaton emptiness is undecidable for a fixed automaton},
  booktitle = {{MFCS} 2025},
  series    = {LIPIcs},
  volume    = {345},
  pages     = {86:1--86:18},
  year      = {2025},
  doi       = {10.4230/LIPIcs.MFCS.2025.86},
  url       = {https://doi.org/10.4230/LIPIcs.MFCS.2025.86},
}

@article{two,
  author  = {Ehrenfeucht, A. and Karhum{\"a}ki, J. and Rozenberg, G.},
  title   = {The (generalized) {Post} correspondence problem with lists consisting of two words is decidable},
  journal = {Theoretical Computer Science},
  volume  = {21},
  number  = {2},
  pages   = {119--144},
  year    = {1982},
  doi     = {10.1016/0304-3975(89)90080-7},
  url     = {https://doi.org/10.1016/0304-3975(89)90080-7}
}

@misc{nearypre,
  author        = {Neary, T.},
  title         = {Undecidability in binary tag systems and the {Post} correspondence problem for four pairs of words},
  year          = {2013},
  eprint        = {1312.6700v1},
  archivePrefix = {arXiv},
  primaryClass  = {cs.FL},
  url           = {https://arxiv.org/abs/1312.6700v1}
}

@misc{halavasalo-pcp4-lean,
	author       = {Halava, V. and Salo, V.},
	title        = {{Lean} formalization of the undecidability of the
	{Post} correspondence problem for four pairs of words},
	year         = {2026},
url     = {https://github.com/vosalo/PCP4}
	}

\clearpage
\appendix
\section{Cyclic appendants for the worked example}\label{app:table}
Entries give lengths and zero-based positions of ones. An absent
index has the empty appendant. A dash denotes a nonempty all-zero
word of the displayed length.

\begin{center}
\small
\begin{tabular}{@{}rrl@{\hspace{2em}}rrl@{}}
\toprule
Instruction & Length & Positions of ones &
Instruction & Length & Positions of ones \\
\midrule
  0&242&5 & 87&464&307 \\
  1&242&1 & 90&242&50 \\
  2&242&2 & 91&484&1,322 \\
  3&242&3 & 92&484&2,322 \\
  4&242&4 & 93&242&1 \\
  5&242&5 & 94&242&2 \\
  6&242&6 & 95&121&0 \\
  11&121&7 & 101&484&1,322 \\
  12&121&8 & 102&484&2,322 \\
  13&242&3 & 103&242&1 \\
  14&242&4 & 104&242&2 \\
  15&242&5 & 105&121&0 \\
  16&242&6 & 120&242&80 \\
  20&252&21 & 121&242&6 \\
  21&252&12 & 122&242&1 \\
  23&242&3 & 123&242&2 \\
  24&242&4 & 124&242&3 \\
  25&242&5 & 125&242&4 \\
  26&121&0 & 126&242&5 \\
  27&242&1 & 127&242&6 \\
  28&242&2 & 132&242&1 \\
  39&202&\text{--} & 133&242&2 \\
  40&242&0,121 & 134&242&3 \\
  41&242&1 & 135&242&4 \\
  42&242&2 & 136&242&5 \\
  45&242&0,121 & 137&242&6 \\
  46&242&0,121 & 141&373&147 \\
  50&252&51 & 142&141&14 \\
  51&252&42 & 144&242&3 \\
  52&464&272 & 145&242&4 \\
  55&252&56 & 146&242&5 \\
  56&252&47 & 147&121&0 \\
  57&464&277 & 148&242&3 \\
  61&484&1,292 & 149&242&4 \\
  62&484&2,322 & 161&242&0,121 \\
  63&242&1 & 171&373&177 \\
  64&242&2 & 172&171&44 \\
  65&121&0 & 175&182&\text{--} \\
  71&484&1,292 & 176&373&177 \\
  72&484&2,322 & 177&181&49 \\
  73&242&1 & 180&172&\text{--} \\
  74&242&2 & 201&373&207 \\
  75&121&0 & 202&201&74 \\
  80&242&80 & 205&152&\text{--} \\
  81&252&72 & 206&373&207 \\
  82&464&302 & 207&211&79 \\
  85&252&86 & 210&142&\text{--} \\
  86&252&77 & & & \\
\bottomrule
\end{tabular}
\end{center}

\end{document}